**This manuscript has been accepted for publication in the Journal of Medical Imaging**

# Information Limits on Regression-Without-Truth Evaluation of Quantitative Imaging Methods

**Yan Liu[a] and Abhinav K. Jha[a,b,*]**
[a]Washington University in St. Louis, Department of Biomedical Engineering, St. Louis, USA
[b]Washington University in St. Louis, Mallinckrodt Institute of Radiology, St. Louis, USA

## Abstract

**Purpose:** Objective evaluation of quantitative imaging (QI) methods on the task of estimating the true quantitative value requires knowledge of ground truth, which is typically unavailable clinically. Regression-without-truth (RWT)-based no-gold-standard evaluation approaches have empirically demonstrated promise in addressing this issue. This motivates a foundational question: Do measurements from QI methods contain sufficient statistical information for estimating the figure of merit (FoM) used to rank the methods without ground truth? In this study, our goal was to use a Cramér–Rao bound (CRB)-based analysis to address this question.

**Approach:** We derived a CRB-based framework to quantify the lower bounds on the variance of the estimated FoMs when evaluating QI methods. Using these bounds, we computed the corresponding probabilities of correctly ranking QI methods and identifying the highest-ranked QI method without ground truth. In numerical studies, under the assumptions of an existing RWT approach, we computed these probabilities for hypothetical QI methods as a function of sample size and for varying degrees of similarity in performance among the methods. We also compared the probabilities of correctly ranking the QI methods without ground truth with the corresponding probabilities when ground truth was available using the proposed framework.

**Results:** The CRB-implied probability of correctly ranking the considered QI methods without ground truth increased with sample size and asymptotically approached 100%. Even for the minimally separated QI methods, our analysis showed that accurate ranking without ground truth was possible given sufficiently large sample sizes. Importantly, the CRB-implied probability of correct ranking without ground truth asymptotically converged to that with ground truth as sample size increased. Similar results were observed for the CRB-implied probability of correctly identifying the most precise method.

**Conclusions:** For the considered study conditions, our findings indicate that measurements obtained from a sufficiently large sample size contained enough statistical information to rank QI methods on the task of precisely estimating the underlying quantitative value without access to ground truth. These findings provide a foundational understanding of these RWT-based no-gold-standard evaluation techniques and motivate development of RWT-based approaches for objective evaluation of QI methods without ground truth.

*E-mail: a.jha@wustl.edu

# 1 Introduction

Medical imaging provides a mechanism to study the physiological properties in human body and thus plays an important role in clinical tasks such as diagnosis, prognosis and treatment response assessment. Beyond qualitative interpretation, quantitative imaging (QI), which involves extracting numerical features from medical images to assist with clinical decision-making, has shown substantial promise across a wide range of applications[1,2]. Examples include the use of metabolic tumor volume and total lesion glycolysis derived from positron emission tomography (PET) to predict cancer treatment response[3]; apparent diffusion coefficient measured using diffusion magnetic resonance imaging (MRI) to monitor cancer therapy response[4]; myocardial blood flow derived from PET for diagnosing cardiac disease[5]; and regional isotope uptake quantified using single-photon emission computed tomography (SPECT) for treatment planning in targeted radionuclide therapy[6]. Given the significance of these application, numerous QI methods have been developed[7–12]. For clinical translation of these QI methods, evaluation of their ability to reliably measure the underlying true quantitative values is essential. Ideally, this evaluation should be performed with patient data but that typically requires the availability of gold standards for the true quantitative values. These are expensive and time consuming to obtain, and often unavailable clinically. Thus, there is an important need for no-gold-standard evaluation (NGSE) techniques to evaluate QI methods in the absence of ground truth.

To evaluate QI methods in the absence of gold standards, a class of regression-without-truth (RWT)-based NGSE approaches have been developed[13–17]. These approaches are based on the premise that, although the true quantitative values are unknown, the measured values result from a specific image formation and quantification process applied to those true values. Thus, a statistical relationship is expected to exist between the measurements and the underlying true values. Specifically, these approaches assume that the measured values are linearly related to the true values, and that the true values are sampled from a parametric distribution. Based on these assumptions, a maximum-likelihood approach is used to estimate the parameters of the linear relationship without access to the true values. From these estimated parameters, a figure of merit (FoM), e.g., noise-to-slope ratio (NSR), is computed to rank QI methods. These RWT-based approaches have shown promise in ranking QI methods without access to any gold standard across various clinical applications, including comparing software packages in cardiac SPECT[18] and segmentation methods in cardiac cine MRI[19] for measuring cardiac ejection fraction, evaluating segmentation methods in diffusion MRI for estimating apparent diffusion coefficient[20], and comparing reconstruction methods in SPECT for estimating mean regional activity uptake[15,21].

As RWT-based NGSE approaches continue to demonstrate promise, there is a growing need to understand these approaches at a foundational level, particularly in terms of quantifying the statistical information contained in the measurements for estimating the FoM values used to rank the QI methods without ground truth. This need is also reinforced by several empirical observations. For example, studies have shown that the performance of these approaches tends to deteriorate with decreasing sample size[15,18]. This observation becomes even more visible when the QI methods have FoM values that are close to each other. However, it is unclear whether this degradation arises from limitation of the algorithms used to perform RWT or from limited statistical information in the available measurements for estimating the FoM values. In such cases, quantifying the limits for estimating the FoM values can provide insights into whether there is room to improve the algorithm in practice or whether the estimation performance is limited by the statistical information available from the measurements.

Another important question is how the absence of ground truth affects the statistical information available for estimating the FoM values used to rank QI methods. We note that, hypothetically, even if ground truth is available, statistical estimation techniques such as least-squares techniques are still needed to estimate the FoM values of different QI methods. These estimates are also imprecise[22], which can impact their reliability in ranking QI methods even with ground truth. Thus, comparing the fundamental limits on FoM estimation with and without ground truth can quantitatively assess the impact of not knowing the true quantitative values on the estimation of the FoMs, and subsequently, the probability of correctly ranking the QI methods. This comparison is also relevant from a practical perspective. While gold-standard measurements may be collected in some clinical settings, obtaining these measurements is difficult, time-consuming, and expensive. Thus, such a comparison can help determine whether the time and costs related to obtaining the gold-standard measurements are warranted.

To understand the performance of RWT-based NGSE approaches at a foundational level, we developed a Cramér–Rao bound (CRB)-based framework to quantify the statistical information contained in the measurements for estimating the FoM values. Specifically, we considered unbiased estimation of FoM values, for which the CRB provides a lower bound on the variance. Since these FoM estimates are subsequently used for tasks of ranking the QI methods or identifying the highest-ranked method, we further computed the probability of correctly ranking and correctly determining the highest-ranked method. Preliminary versions of the work described in this paper have been presented previously[23].

## 2 Theory

We develop the framework under the same model assumptions as the RWT-based NGSE approaches[13–17]. We first derive the log-likelihood function of the quantitative measurements obtained using different QI methods, which is then used to obtain the CRB for estimating the FoM values. The CRB quantifies the statistical information available for estimating the FoM values and is used to compute the corresponding probabilities of correctly ranking the QI methods and identifying the highest-ranked method.

## *2.1 Deriving the Log-likelihood Function*

Consider a set of $K$ QI methods being used to measure a certain quantitative value from a population consisting of $P$ samples. For the $p^{th}$ sample, denote the true quantitative value by $a_p$ and the corresponding measured value given by the $k^{th}$ QI method by $\hat{a}_{p,k}$. A linear relationship is assumed between the measured and true quantitative values characterized by a slope, a bias and a zero-mean Gaussian distributed noise term. Denote the slope and bias terms for the $k^{th}$ QI method by $u_k$ and $v_k$, respectively. Denote the zero-mean Gaussian distributed noise terms of $K$ QI methods by $\mathcal{N}(0, \boldsymbol{\Sigma})$ with covariance matrix denoted by $\boldsymbol{\Sigma}$. For the $p^{th}$ sample, the relationship between the measured quantitative values yielded by $K$ QI methods and the true value can be written as follows:

$$\begin{bmatrix} \hat{a}_{p,1} \\ \hat{a}_{p,2} \\ \vdots \\ \hat{a}_{p,K} \end{bmatrix} = \begin{bmatrix} u_1 a_p + v_1 \\ u_2 a_p + v_2 \\ \vdots \\ u_K a_p + v_K \end{bmatrix} + \mathcal{N}(0, \boldsymbol{\Sigma}). \tag{1}$$

For the $K$ QI methods, denote the slope terms, i.e. $\{u_k, k = 1, \ldots, K\}$, by the vector $\boldsymbol{u}$ and the bias terms, i.e. $\{v_k, k = 1, \ldots, K\}$, by the vector $\boldsymbol{v}$. Denote the set $\{\boldsymbol{u}, \boldsymbol{v}\}$ by $\boldsymbol{\Theta}$. For the $p^{th}$ sample, denote the measurements yielded by $K$ QI methods, i.e., $\{\hat{a}_{p,k}, k = 1, \ldots, K\}$, by $\widehat{\boldsymbol{A}}_p$. Based on Eq. (1), we can write the probability of observing $\widehat{\boldsymbol{A}}_p$ given the knowledge of $\{a_p, \boldsymbol{\Theta}, \boldsymbol{\Sigma}\}$ as

$$\text{pr}\left(\widehat{\boldsymbol{A}}_p \middle| a_p, \boldsymbol{\Theta}, \boldsymbol{\Sigma}\right) = \mathcal{N}\left(\boldsymbol{u} a_p + \boldsymbol{v}, \boldsymbol{\Sigma}\right), \tag{2}$$

where $\mathrm{pr}(x)$ denotes the probability of a random variable $x$.

Next, the true value $a_p$ is assumed to be sampled from a parametric distribution characterized by a vector $\boldsymbol{\Omega}$. Denote the true value distribution as $\mathrm{pr}(a_p|\boldsymbol{\Omega})$. Denote the set of linear-relationship parameters of $K$ QI methods and the true value distribution parameters, by $\boldsymbol{\Gamma} = \{\boldsymbol{\Theta}, \boldsymbol{\Sigma}, \boldsymbol{\Omega}\}$. Then, we can write the joint probability distribution of the measured value for the $p^{th}$ sample, $\widehat{\boldsymbol{A}}_p$, and the true value, $a_p$, as

$$\mathrm{pr}\left(\widehat{\boldsymbol{A}}_p, a_p \middle| \boldsymbol{\Gamma}\right) = \mathrm{pr}\left(\widehat{\boldsymbol{A}}_p \middle| a_p, \boldsymbol{\Theta}, \boldsymbol{\Sigma}\right) \mathrm{pr}\left(a_p | \boldsymbol{\Omega}\right). \tag{3}$$

Marginalizing Eq. (3) over the true value $a_p$ yields

$$\mathrm{pr}\left(\widehat{\boldsymbol{A}}_p | \boldsymbol{\Gamma}\right) = \int \mathrm{pr}\left(\widehat{\boldsymbol{A}}_p | a_p, \boldsymbol{\Theta}, \boldsymbol{\Sigma}\right) \mathrm{pr}\left(a_p | \boldsymbol{\Omega}\right) da_p. \tag{4}$$

Denote $\widehat{\boldsymbol{\mathcal{A}}} = \{\widehat{\boldsymbol{A}}_p, p = 1, \ldots, P\}$ as the measured values yielded by $K$ QI methods for $P$ samples. By assuming that the $P$ true values are independent, using Eq. (4), we can obtain the log-likelihood function of all measured quantitative values for all $P$ samples, denoted by $\mathcal{L}(\boldsymbol{\Gamma}|\widehat{\boldsymbol{\mathcal{A}}})$, as below:

$$\begin{aligned} \mathcal{L}\left(\boldsymbol{\Theta}, \boldsymbol{\Sigma}, \boldsymbol{\Omega} | \widehat{\boldsymbol{\mathcal{A}}}\right) &= \ln \prod_{p=1}^{P} \mathrm{pr}\left(\widehat{\boldsymbol{A}}_p | \boldsymbol{\Gamma}\right) \\ &= \sum_{p=1}^{P} \ln \mathrm{pr}\left(\widehat{\boldsymbol{A}}_p | \boldsymbol{\Gamma}\right), \end{aligned} \tag{5}$$

where $\mathrm{pr}(\widehat{\boldsymbol{A}}_p|\boldsymbol{\Gamma})$ is given in Eq.(4).

## *2.2 Cramér–Rao Bound of the Figure of Merit*

Denote the Fisher information matrix (FIM) for $\Gamma$ by $F$, the $(i,j)^{th}$ element of this FIM can be computed using the following equation:

$$F_{i,j} = \left\langle \frac{\partial \mathcal{L}\left(\boldsymbol{\Gamma} | \widehat{\boldsymbol{\mathcal{A}}}\right)}{\partial \Gamma_i} \frac{\partial \mathcal{L}\left(\boldsymbol{\Gamma} | \widehat{\boldsymbol{\mathcal{A}}}\right)}{\partial \Gamma_j} \right\rangle_{\widehat{\boldsymbol{\mathcal{A}}} \,|\, \mathbf{T}}. \tag{6}$$

The expectation in the above equation is taken with respect to the density of the data at $\boldsymbol{\Gamma}$. Using the expression for the log-likelihood given by Eq. (5), we can derive that:

$$F_{i,j} = P \int \frac{1}{\mathrm{pr}(\widehat{\boldsymbol{A}}_p|\boldsymbol{\Gamma})} \frac{\partial \mathrm{pr}(\widehat{\boldsymbol{A}}_p|\boldsymbol{\Gamma})}{\partial \Gamma_i} \frac{\partial \mathrm{pr}(\widehat{\boldsymbol{A}}_p|\boldsymbol{\Gamma})}{\partial \Gamma_j} d^K \widehat{\boldsymbol{A}}_p. \tag{7}$$

Substituting the expression for $\mathrm{pr}(\widehat{\boldsymbol{A}}_p|\boldsymbol{\Gamma})$ from Eq. (4) into Eq. (7), we can compute the elements of the FIM numerically. Taking the inverse of $\boldsymbol{F}$ yields the CRB matrix for all the parameters $\boldsymbol{\Gamma}$, denoted by $\mathrm{CRB}(\boldsymbol{\Gamma})$.

From the estimated linear relationship parameters, FoMs can be computed to rank the QI methods based on quantitative performance[19]. For example, assuming that the measured and true values are linearly related, the estimated slope and bias terms can be used to calibrate the measured values, which then leads to the scaling of the noise standard deviation by the slope term. Thus, the noise-to-slope ratio provides a FoM for precision of the QI method[13,14].

Denote the FoM for the $k^{th}$ QI method by $\gamma_k$ and let $\boldsymbol{\gamma} = \{\gamma_k, k = 1, \ldots, K\}$. To compute the CRB matrix of the NSR values, we first consider the function that maps all the parameters, $\boldsymbol{\Gamma}$, to the FoM values, $\boldsymbol{\gamma}$. We then compute the Jacobian matrix of this function, denoted by $\boldsymbol{J}$. The CRB matrix of the FoMs can then be computed using the following equation[24]:

$$\mathrm{CRB}(\boldsymbol{\gamma}) = \boldsymbol{J}[\mathrm{CRB}(\boldsymbol{\Gamma})]\boldsymbol{J}^T. \tag{8}$$

For the case where the FoM is NSR and a specifically considered RWT-based approach[13,14], the process to obtain the CRB is shown in Appendix A.

### 2.3 *Deriving the CRB-implied Ranking Probability*

In the RWT-based approaches, the estimated FoMs are typically used to rank the QI methods[15], and in some cases, identify the highest-ranked method[15]. Thus, we next derive the probability of correctly ranking the QI methods when the covariance of the unbiased FoM estimates attains the CRB matrix. For unbiased estimation of the FoMs, the covariance matrix of the estimates is lower bounded by the CRB matrix derived in Sec. 2.2. Asymptotically, the estimated FoMs, $\hat{\boldsymbol{\gamma}}$, are approximately Gaussian distributed as

$$\hat{\boldsymbol{\gamma}} \sim \mathcal{N}\big(\boldsymbol{\gamma}, \mathrm{CRB}(\boldsymbol{\gamma})\big), \tag{9}$$

where $\boldsymbol{\gamma} = \{\gamma_k, k = 1, \ldots, K\}$ denotes the true FoM values of the QI methods.

As discussed in Sec. 2.2, the RWT-based approaches commonly use NSR as the FoM, where a smaller NSR indicates a more precise QI method. For $K$ QI methods, let $\pi$ denote the QI method indices $\{1, \ldots, K\}$ that sorts the true NSR values in ascending order,

$$\gamma_{\pi(1)} < \gamma_{\pi(2)} < \cdots < \gamma_{\pi(K)}, \tag{10}$$

where $\pi(1)$ and $\pi(K)$ denote the index of the QI method with the smallest true NSR value (most precise) and largest true NSR value (least precise), respectively. To correctly rank the $K$ QI methods from the estimated FoM values, the estimated FoM values $\hat{\boldsymbol{\gamma}}$ should preserve this order. Thus, to obtain the probability of correctly ranking all $K$ QI methods when the variance of the NSR values attains the CRB, we integrate the area under the PDF given by Eq. (9):

$$P_{cr} = \int \cdots \int_{\hat{\gamma}_{\pi(1)} < \hat{\gamma}_{\pi(2)} < \cdots < \hat{\gamma}_{\pi(K)}} \mathrm{pr}(\hat{\gamma}_1, \hat{\gamma}_2, \ldots, \hat{\gamma}_K) d^K \hat{\boldsymbol{\gamma}}. \tag{11}$$

We refer to this term $P_{cr}$ as CRB-implied probability of correct ranking.

We can similarly compute the probability of correctly identifying the most precise QI method, an assessment that is often of interest in clinical practice. Correctly identifying the most precise QI method requires only that the estimated NSR of method $\pi(1)$, which has the smallest true NSR, be smaller than the estimated NSRs of all other methods, regardless of the ordering among the remaining $K - 1$ methods. Thus, the probability of correctly identifying the most precise QI method, is obtained by integrating the PDF given by Eq. (9) as follows:

$$P_{ci} = \int \cdots \int_{\hat{\gamma}_{\pi(1)} < \hat{\gamma}_j, \forall j \neq \pi(1)} \mathrm{pr}(\hat{\gamma}_1, \hat{\gamma}_2, \ldots, \hat{\gamma}_K) d^K \hat{\boldsymbol{\gamma}}, \tag{12}$$

We refer to $P_{ci}$ as the CRB-implied probability of correctly identifying the most precise method. Eqs. (11) and (12) hold for an arbitrary number of QI methods, $K$, and for any ordering, $\pi$, of the true FoM values.

As an illustration of Eqs. (11) and (12) above, consider three QI methods (i.e., $K = 3$), whose true NSR values have the order $\gamma_2 < \gamma_1 < \gamma_3$, i.e., the order in Eqs. (11)-(12) is $\pi = \{2, 1, 3\}$. Substituting this order into Eq. (11) gives the CRB-implied probability of correctly ranking the three QI methods as follows:

$$P_{cr} = \iiint_{\hat{\gamma}_2 < \hat{\gamma}_1 < \hat{\gamma}_3} \mathrm{pr}(\hat{\gamma}_1, \hat{\gamma}_2, \hat{\gamma}_3) d^3 \hat{\boldsymbol{\gamma}}. \tag{13}$$

Substituting $K = 3$ and the order $\pi$ into Eq. (12) gives the CRB-implied probability of correctly identifying the most precise method as follows:

$$P_{ci} = \iiint_{\hat{\gamma}_2 < \hat{\gamma}_1 \& \hat{\gamma}_2 < \hat{\gamma}_3} \mathrm{pr}(\hat{\gamma}_1, \hat{\gamma}_2, \hat{\gamma}_3) d^3 \hat{\boldsymbol{\gamma}}. \tag{14}$$

# 3 Experiments

We now illustrate the use of the proposed framework to compute the CRB-implied probability of correct ranking under different scenarios. In this study, we assumed that the noise across different QI methods was uncorrelated and the true values followed a parametric distribution bounded between zero to one. Detailed derivations of the CRB-implied probability of correct ranking under these assumptions are provided in Appendix A.

In the studies below, we considered comparing three hypothetical QI methods. To compute the CRB-implied probability of correct ranking, as per Eqs. (13)-(14), the multi-dimensional Gaussian integrals in those equations were computed numerically using the integral3 function in MATLAB®

R2022b with an iterated adaptive quadrature method[25]. In this approach, the three-dimensional integral is evaluated through nested integrations over the three dimensions. The absolute and relative error tolerances were set to $10^{-10}$ and $10^{-6}$, respectively.

To aid interpretation of the CRB-implied probability, we compared it with the empirical probability of correct ranking obtained using an existing RWT approach based on the same model assumptions[13,14]. This comparison is not intended as a benchmark for the proposed framework. Instead, it illustrates how the empirical ranking performance of the considered RWT approach compares with the CRB-implied probability of correct ranking.

To obtain the empirical probability of correct ranking of considered RWT approach, we first sampled a certain number of true values from a specified beta distribution. We then simulated measurements for three hypothetical QI methods, with the measured values linearly related to the true values. The measurements were input to the considered RWT approach[13,14], which estimates the linear relationship parameters using a maximum-likelihood method. From the estimated parameters, we computed the estimated NSR values and used them to rank the QI methods based on precision. These studies were conducted for 500 realizations to compute the empirical probabilities of correctly ranking the three hypothetical QI methods and identifying the most precise method. For each realization, both the true values and the corresponding noisy measurements were regenerated to reflect variation from both the true values and the measurement noise. We chose 500 realizations because the probability estimates stabilized approximately beyond that number, as shown in Appendix B. We refer to this as the empirically estimated probability in the Results section.

To quantitatively assess the agreement between the empirically estimated and the CRB-implied ranking probability, we computed the 95% Wilson confidence interval for the empirically estimated probability and then assessed whether the corresponding CRB-implied probability fell within this interval for both correctly ranking all QI methods and correctly identifying the most precise method.

### *3.1 The CRB-Implied Ranking Probabilities for Different Sample Sizes*

We used the proposed framework to analyze how sample size affects the statistical information available for estimating the FoM values, and consequently the probability of correctly ranking the QI methods. For this analysis, the slope, bias and noise standard deviation parameters of the three hypothetical QI methods were set to $\{1.1,1.05,0.9\}$, $\{-0.1,0,0.1\}$ and $\{0.15,0.08,0.18\}$, respectively. The true values were sampled from a right-skewed Beta distribution with shape parameters 1.5 and 2. The number of samples was varied from 25 to 300. In parallel, we also computed the empirically estimated probability of correct ranking using the considered RWT approach with the same model parameters and sample sizes.

We also investigated the effect of sample size on the CRB-implied ranking probabilities for symmetric and left-skewed Beta distributions of the true values. The experimental settings and corresponding results are provided in Appendix C.

### *3.2 The CRB-Implied Ranking Probabilities for Different Separations of True FoMs*

As mentioned in the Introduction, the performance of RWT-based approaches to correctly rank QI methods tends to decrease when these methods have similar performance. We quantitatively examined this variation as the degree of separation between the true FoM values changes. To perform this analysis, we computed the CRB-implied ranking probabilities for different sets of QI methods with progressively smaller differences in the true NSR values.

In this experiment, the first set of hypothetical methods were as defined in Sec. 3.1, where the true NSR values for the three methods was $\{0.14, 0.08, 0.2\}$. Two other sets of hypothetical QI methods had the same slope and bias as the first set of methods, with the noise standard deviations set to $\{0.15, 0.1, 0.15\}$ and $\{0.15, 0.11, 0.14\}$. This yielded the true NSR values for the second and third set of methods as $\{0.14, 0.10, 0.17\}$ and $\{0.14, 0.11, 0.16\}$, respectively. We thus note that for these three sets of methods, the separation of the true NSR values was progressively lower, as also illustrated in Fig. 1. Accordingly, we refer to these methods as well-separated, moderately separated and slightly separated QI methods. The true values followed the same right-skewed Beta distribution as in Sec. 3.1. The CRB-implied probability and empirically estimated probability were computed for each set of methods over different sample sizes.

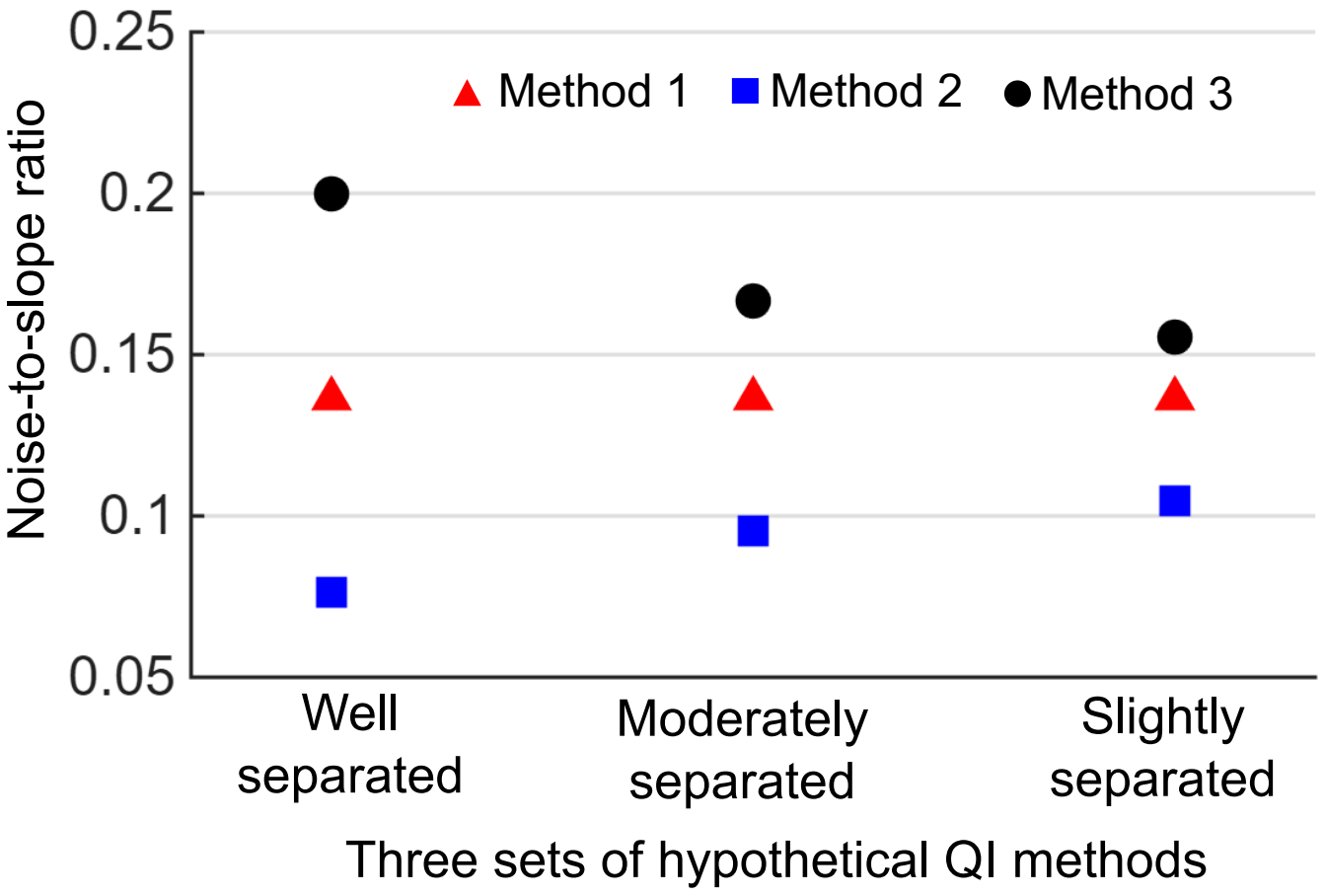

**Fig. 1** Separation of the true NSR values of three sets of hypothetical QI methods.

### *3.3 The CRB-Implied Ranking Probabilities for Evaluation With and Without Ground Truth*

As mentioned in Sec. 1, even if ground truth were available, estimating the linear-relationship parameters and corresponding FoMs under the RWT model assumptions still requires use of estimation procedures such as the least-squares technique[22]. The unbiased estimates would also have variances lower bounded by the CRB, and thus a corresponding CRB-implied ranking probability can be derived. This enables quantitative assessment of the impact of the absence of ground truth on estimating the NSR values and on ranking the QI methods.

To conduct this study, we derived the CRB for FoM estimation and the corresponding CRB-implied probability of correct ranking when the ground truth is known, as detailed in Appendix D. For this experiment, we again considered the three sets of hypothetical QI methods defined in Sec. 3.2, providing a setup to study performance for different separations of true NSR values. For each set of QI methods, we computed the CRB-implied probabilities with and without ground truth over different sample sizes.

# 4 Results

## *4.1 The CRB-Implied Ranking Probabilities for Different Sample Sizes*

Fig. 2 compares the CRB-implied and the empirically estimated probability of correctly ranking all the QI methods (Fig. 2(a)) and correctly identifying the most precise method (Fig. 2(b)) for different numbers of samples. The error bars denote the 95% Wilson confidence intervals of the empirically estimated probabilities. We observed that the CRB-implied probabilities fell within the corresponding 95% Wilson confidence intervals of the empirically estimated probabilities in all cases, indicating the CRB-implied and empirically estimated ranking probabilities were compatible within simulation uncertainty. Moreover, we observed from Fig. 2 that the CRB-implied probabilities increased with sample size, asymptotically approaching 100%. This implies that increasing the sample size provided more information for estimating the NSR values, thereby increasing the probabilities of correctly ranking the QI methods and identifying the most precise method without ground truth. Similar findings were observed for additional true-value distributions, as presented in Appendix C.

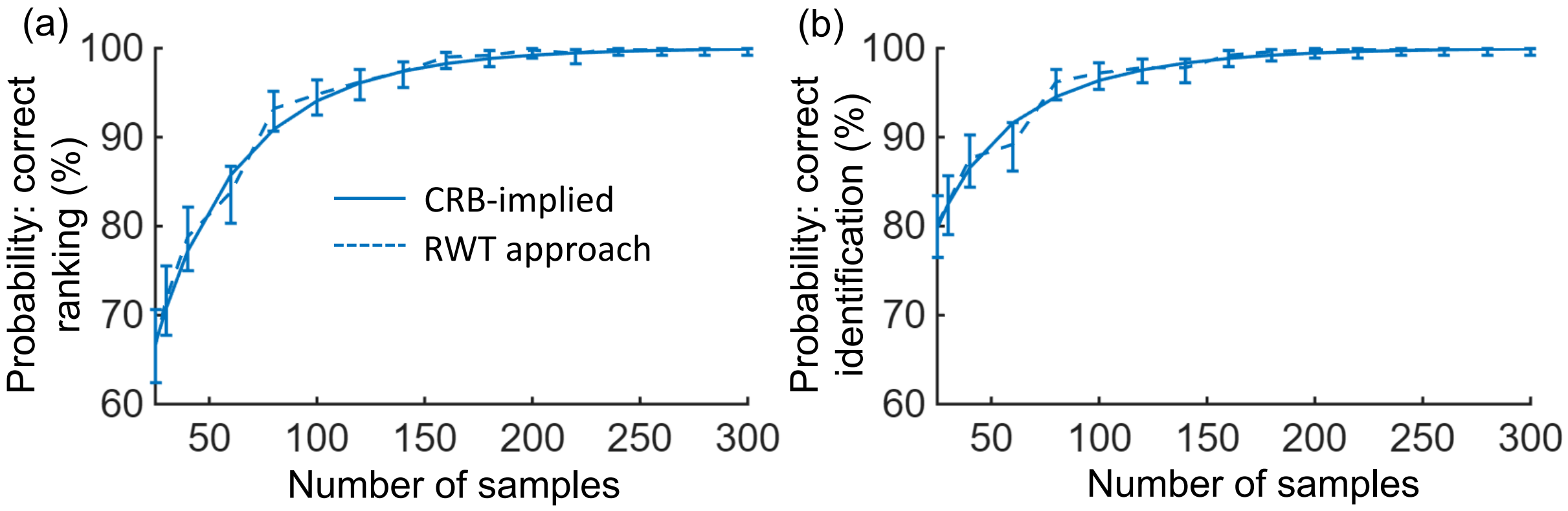

**Fig. 2** Comparison of the CRB-implied probabilities (solid lines) vs. the empirically estimated probabilities (dashed lines) for (a) correctly ranking all the QI methods and (b) correctly identifying the most precise method with different numbers of samples. Error bars denote the 95% Wilson confidence intervals of the empirically estimated probabilities.

## *4.2 The CRB-Implied Ranking Probabilities for Different Separations of True FoMs*

Fig.3(a) compares the CRB-implied ranking probabilities with the empirically estimated probabilities for different separations of the true NSR values. In all three experiments, we observed that the CRB-implied ranking probabilities fell within the corresponding 95% Wilson confidence intervals of the empirically estimated probabilities at all investigated sample sizes, supporting compatibility between the empirically estimated and CRB-implied ranking probabilities within simulation uncertainty. We further observed that the CRB-implied ranking probability decreased as the separation of true NSR values decreased, indicating the increased difficulty of ranking QI methods with closer NSR values. Note that even when QI methods were slightly separated, for large sample size, the CRB-implied ranking probability was high. Similar results were observed for the task of correctly identifying the most precise method, as shown in Fig. 3(b). Here again, the CRB-implied probabilities fell within the corresponding 95% Wilson confidence intervals of the empirically estimated probabilities at all considered sample sizes for all three sets of QI methods.

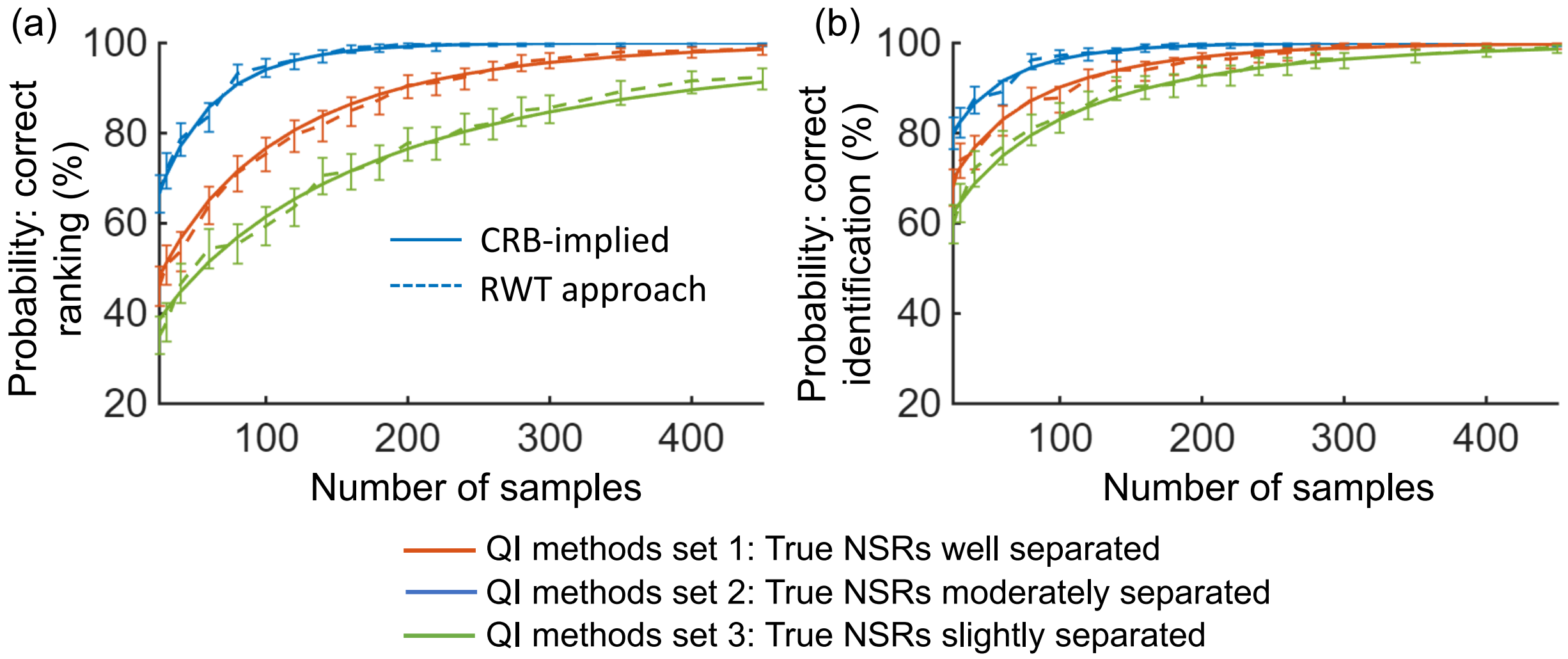

**Fig. 3** Comparison of the CRB-implied probabilities (solid lines) vs. the empirically estimated probabilities (dashed lines) for (a) correctly ranking all the QI methods and (b) correctly identifying the most precise method for different separations of the true NSR values. Error bars denote the 95% Wilson confidence intervals of the empirically estimated probabilities.

### *4.3 The CRB-Implied Ranking Probabilities for Evaluation With and Without Ground Truth*

Fig.4(a) compares the CRB-implied probabilities of correctly ranking all QI methods with and without ground truth. As the sample size increased, the CRB-implied probabilities for evaluation without ground truth approached those for evaluation with ground truth, and both approached 100% for all three sets of QI methods. A similar trend was observed for correctly identifying the most precise method, as shown in Fig.4(b).

We also computed the asymptotic relative efficiency (ARE)[26] of FoM estimation without ground truth relative to estimation with ground truth, which is defined as the ratio of the CRB with ground truth to that without ground truth. The ARE values for all three FoMs and all three sets of QI methods were below unity, as reported in Appendix E, Table 1, indicating reduced efficiency of FoM estimates in the absence of ground truth. To further assess the impact on the downstream ranking tasks, we computed the ratio of the CRB-implied probability without ground truth to that with ground truth for both correctly ranking all QI methods and correctly identifying the most precise QI method, as shown in Figs. 4(c) and Figs. 4(d). For both tasks, we observed that these ratios approached unity as the sample size increased, even though the ARE values were below unity.

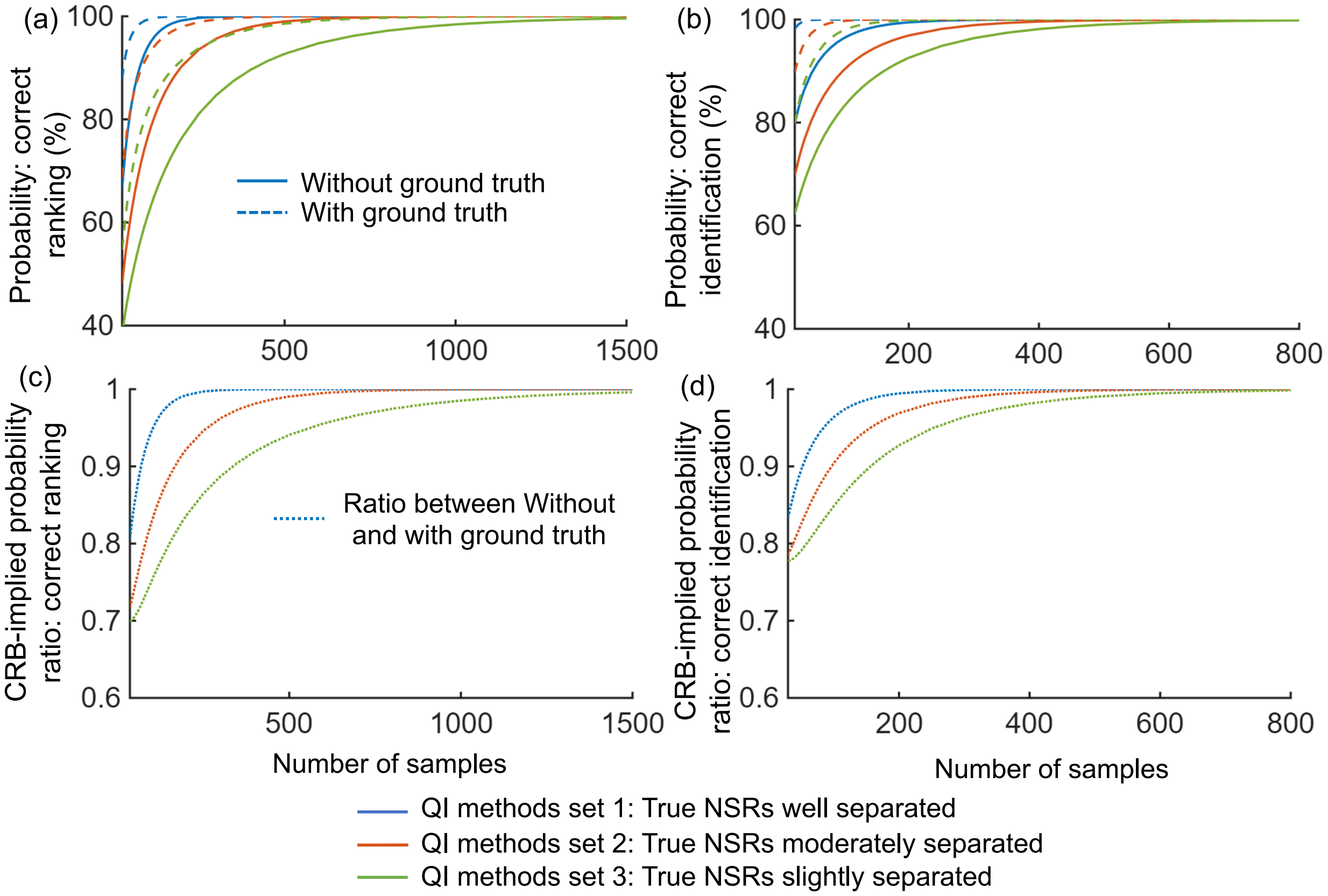

**Fig. 4** Comparison of the CRB-implied probabilities for evaluation without ground truth (solid lines) and with ground truth (dashed lines) for (a) correctly ranking the QI method and (b) correctly identifying the most precise method. CRB-implied probability ratios for (c) correct ranking and (d) correct identification, where the ratio is defined as the CRB-implied probability without ground truth divided by that with ground truth.

## 5 Discussion

Given the empirical promise that the RWT-based NGSE approaches are demonstrating in ranking QI methods without ground truth, a foundational question is whether measurements of QI methods contain sufficient statistical information to estimate the FoMs that are used to rank the methods. Towards answering this question, we developed a CRB-based framework that quantifies the lower bound on the variance of the estimated FoMs. The bounds were then used to quantify the corresponding probabilities of correctly ranking the QI methods and identifying the highest-ranked QI method without ground truth.

As mentioned in the Introduction, the performance of RWT approaches has been observed to be affected by sample size. The CRB-based analysis provides insights into this observation. We note that the CRB-implied ranking probability increased with sample size across all investigated conditions (Figs. 2-3). This indicates that larger sample sizes provided more statistical information for estimating the FoM values and further for ranking the QI methods. The analysis also helps understand how the information available for ranking the methods varies with degree of separation between the true FoMs of the QI methods. Our results in Fig. 3 show that the CRB-implied ranking probability decreased as the separation of the NSR values between the QI methods decreased. However, even when the QI methods had only slightly separated NSR values, a high CRB-implied probability of correct ranking was achieved with a sufficiently large sample size. We acknowledge here that these results are based on the three sets of QI methods considered in this study. Further studies involving a broader range of QI methods and performance differences can help assess the generality of these results.

The CRB-based framework provides a mechanism to assess and quantify the impact of the absence of ground truth on estimating the FoM values used to rank QI methods. Using this framework, we observed that the CRB-implied probability of correct ranking without ground truth converged toward that with ground truth as the sample size increased, with both asymptotically approaching 100% (Fig. 4). In clinical settings, evaluation using gold standards requires collecting gold-standard data, which is often difficult, time-consuming, and expensive. These findings therefore indicate that, when sufficiently large patient cohorts are available, RWT-based NGSE approaches may provide a practical alternative to collecting gold-standard data while achieving close performance in ranking QI methods and identifying the most precise method.

The proposed framework can help determine whether there is room to improve an RWT technique in practice, or is the algorithm limited by the statistical information available for estimating the FoM values. For the RWT approach we considered in our study, the CRB-implied probability fell in the 95% Wilson confidence intervals of the empirically estimated probability (Figs. 2-3), suggesting that the RWT approach performed comparably to the CRB-implied ranking performance within simulation uncertainty. However, in case the empirical performance of an RWT approach were to be substantially lower than the CRB-implied ranking performance, this may indicate room for improving that RWT approach, provided the FoM estimates obtained using the RWT technique were approximately unbiased and normally distributed. Thus, the proposed framework can help with the development of RWT approaches.

The proposed framework can also guide the use of RWT-based approaches to evaluate QI methods in clinical settings. To describe this, note that before conducting evaluation with patient data, one option is to conduct a realistic simulation study with each of the candidate QI methods[27–29], where the ground truth is known. From these studies, we can estimate parameters that describe the relationship between the true and measured values for the considered QI methods in the simulation setup. We can compute an approximate CRB-implied ranking performance at the estimated parameter value given a specific number of samples. If this approximate CRB-implied ranking probability is low, this cautions the user regarding the application of RWT approaches to the clinical data. It should be noted that the estimated parameters from the simulation study may have uncertainties, which can propagate into the computed CRB and the corresponding ranking probability. Quantifying the impact of such propagation of uncertainty requires further investigations.

Several limitations in the proposed study need to be considered. The computation of the CRB-implied probability assumes that the FoM estimates are unbiased, with covariance matrix attaining the CRB matrix, and following a multivariate normal distribution. Estimators satisfying these properties may not exist particularly at small sample sizes. Thus, the CRB-implied probability should be interpreted with caution in the small-sample-size regime. Similarly, the framework may not be applicable for estimators that could yield biased FoM estimates, such as a previously proposed maximum-a-posterior-based RWT approach[30]. Bayesian CRB-based approaches[31] may provide a mechanism to characterize the information available for estimating FoMs in such cases and represent an important direction for future research. The framework also depends on the statistical model of the RWT-based NGSE approaches. Therefore, the formulation developed here is not directly justified for settings where this model may not hold, such as the absence of a linear relationship between true and measured values. Extending the framework to such settings requires further investigation.

Our experimental analysis was also limited to a specific RWT model, Beta-distributed true values, and NSR as the FoM. While we studied the application of the framework for different hypothetical QI methods and for different shapes of the Beta distribution, studies involving other RWT models, true value distributions, and FoM choices can help assess the framework’s generalizability. Finally, the framework focuses on quantifying the probability of correctly ranking the QI methods and not on whether the differences between the estimated FoMs for these methods are statistically significant. Extending the framework to quantify the ability to detect statistically significant differences in the estimated FoM values may provide additional information for evaluating QI methods and represents another future direction.

# 6 Conclusion

We developed a Cramér–Rao bound (CRB)-based framework to quantify the lower bounds on the variance of the estimated figures of merit (FoMs) under the regression-without-truth (RWT) model. Using these bounds, we computed the corresponding probability of correctly ranking the QI methods and identifying the highest-ranked QI method without ground truth. Our study demonstrates that, under the considered RWT model assumptions, measurements from sufficiently large samples contain enough statistical information to estimate the FoM values and thereby accurately rank the QI methods without ground truth. Furthermore, with a sufficiently large number of samples, the CRB-implied ranking probability of evaluation without ground truth asymptotically approaches that of evaluation with ground truth. These findings provide theoretical insights into the information limits for objective evaluation of QI methods without ground truth. Results from our analysis motivate development of RWT-based no-gold-standard evaluation approaches for objective evaluation of QI methods without ground truth.

# Appendix A: Computation of CRB-Implied Ranking Probability Under the Same Assumptions of the Considered RWT Approach

We compute the CRB-implied ranking probability using the proposed framework under the assumptions that the noise of different QI methods is uncorrelated, and the true values follow Beta distribution. The first step is to derive the log-likelihood function. Denote the standard deviation of the noise for the $k^{th}$ QI method by $\sigma_k$. With the assumption that the noise of different QI methods is uncorrelated, using Eq. (2), we can write the probability of all the measurements for the $p^{th}$ sample as

$$\mathrm{pr}\left(\hat{\boldsymbol{A}}_p|a_p, \boldsymbol{\Theta}, \boldsymbol{\Sigma}\right) = \prod_{k=1}^{K} \frac{1}{\sqrt{2\pi}\sigma_k} \exp\left(-\frac{1}{2\sigma_k^2}\left(\hat{a}_{p,k} - u_k a_p - v_k\right)^2\right), \tag{15}$$

where $\boldsymbol{\Theta} = \{u_k, v_k, k = 1,2,..,K\}$ denotes the slope and bias terms for $K$ QI methods, $\boldsymbol{\Sigma} = \{\sigma_k, k = 1, \ldots, K\}$ denotes the standard deviation terms for $K$ QI methods.

The true quantitative values, $\{a_p\}$, are assumed to be sampled from Beta distribution:

$$\mathrm{pr}\left(a_p|\boldsymbol{\Omega}\right) = \frac{a_p^{\alpha-1}\left(1 - a_p\right)^{\beta-1}}{B(\alpha, \beta)}, \tag{16}$$

where $\boldsymbol{\Omega} = \{\alpha, \beta\}$ controls the shape of the Beta distribution. $B(\alpha, \beta) = \int_0^1 a_p^{\alpha-1}\left(1 - a_p\right)^{\beta-1} da_p$ is the normalization term.

Using Eq. (4), marginalizing over the true value $a_p$ yields

$$\mathrm{pr}\left(\hat{\boldsymbol{A}}_p|\boldsymbol{\Gamma}\right) = \int \mathrm{pr}\left(a_p|\boldsymbol{\Omega}\right) \prod_{k=1}^{K} \frac{1}{\sqrt{2\pi}\sigma_k} \exp\left(-\frac{1}{2\sigma_k^2}\left(\hat{a}_{p,k} - u_k a_p - v_k\right)^2\right) da_p, \tag{17}$$

where $\boldsymbol{\Gamma} = \{\boldsymbol{\Theta}, \boldsymbol{\Sigma}, \boldsymbol{\Omega}\}$ denotes all the parameters.

Substituting Eq. (16)-(17) into Eq. (5), we can obtain the log-likelihood function of the measurements for all $P$ samples showing below:

$$\mathcal{L}\left(\boldsymbol{\Gamma}|\{\hat{\boldsymbol{A}}_p\}\right) = \sum_{p=1}^{P} \ln \int \mathrm{pr}\left(a_p|\boldsymbol{\Omega}\right) \prod_{k=1}^{K} \frac{1}{\sqrt{2\pi}\sigma_k} \exp\left(-\frac{1}{2\sigma_k^2}\left(\hat{a}_{p,k} - u_k a_p - v_k\right)^2\right) da_p. \tag{18}$$

Based on Hoppin’s work[32], the expressions for the partial derivatives of $\mathrm{pr}\left(\hat{\boldsymbol{A}}_p|\boldsymbol{\Gamma}\right)$ can be written as follows:

$$\frac{\partial \mathrm{pr}(\hat{\boldsymbol{A}}_p|\boldsymbol{\Gamma})}{\partial u_i} = \int \mathrm{pr}(a_p|\mathbf{\Omega}) \prod_{k=1}^{K} \frac{1}{\sqrt{2\pi}\sigma_k} \exp\left(-\frac{1}{2\sigma_k^2}(\hat{a}_{p,k} - u_k a_p - v_k)^2\right) \cdot \left(\frac{a_p}{\sigma_i^2}(\hat{a}_{p,i} - u_i a_p - v_i)\right) da_p, \tag{19}$$

$$\frac{\partial pr(\hat{\boldsymbol{A}}_p|\boldsymbol{\Gamma})}{\partial v_i} = \int pr(a_p|\mathbf{\Omega}) \prod_{k=1}^{K} \frac{1}{\sqrt{2\pi}\sigma_k} exp\left(-\frac{1}{2\sigma_k^2}(\hat{a}_{p,k} - u_k a_p - v_k)^2\right) \cdot \left(\frac{1}{\sigma_i^2}(\hat{a}_{p,i} - u_i a_p - v_i)\right) da_p, \tag{20}$$

$$\frac{\partial \mathrm{pr}(\hat{\boldsymbol{A}}_p|\boldsymbol{\Gamma})}{\partial \sigma_i} = \int \mathrm{pr}(a_p|\mathbf{\Omega}) \prod_{k=1}^{K} \frac{1}{\sqrt{2\pi}\sigma_k} \exp\left(-\frac{1}{2\sigma_k^2}(\hat{a}_{p,k} - u_k a_p - v_k)^2\right) \cdot \left(\frac{1}{\sigma_i^3}(\hat{a}_{p,i} - u_i a_p - v_i)^2 - \frac{1}{\sigma_i}\right) da_p, \tag{21}$$

$$\frac{\partial \mathrm{pr}(\hat{\boldsymbol{A}}_p|\boldsymbol{\Gamma})}{\partial \alpha} = \int \mathrm{pr}(a_p|\mathbf{\Omega}) \prod_{k=1}^{K} \frac{1}{\sqrt{2\pi}\sigma_k} \exp\left(-\frac{1}{2\sigma_k^2}(\hat{a}_{p,k} - u_k a_p - v_k)^2\right) \cdot \left(\ln(a_p) - \frac{\partial B(\alpha,\beta)}{\partial \alpha}/B(\alpha,\beta)\right) da_p, \tag{22}$$

$$\frac{\partial \mathrm{pr}(\hat{\boldsymbol{A}}_p|\boldsymbol{\Gamma})}{\partial \beta} = \int \mathrm{pr}(a_p|\mathbf{\Omega}) \prod_{k=1}^{K} \frac{1}{\sqrt{2\pi}\sigma_k} \exp\left(-\frac{1}{2\sigma_k^2}(\hat{a}_{p,k} - u_k a_p - v_k)^2\right) \cdot \left(\ln(1 - a_p) - \frac{\partial B(\alpha,\beta)}{\partial \beta}/B(\alpha,\beta)\right) da_p, \tag{23}$$

where $\frac{\partial B(\alpha,\beta)}{\partial \alpha} = \int_0^1 \ln(a_p) a_p^{\alpha-1}(1 - a_p)^{\beta-1} da_p$, $\frac{\partial B(\alpha,\beta)}{\partial \beta} = \int_0^1 \ln(1 - a_p) a_p^{\alpha-1}(1 - a_p)^{\beta-1} da_p$.

Using Eq. (7) and Eq. (17) in conjunction with Eq. (19)-(23), we can compute the Fisher information matrix numerically. The CRB matrix of parameters $\mathbf{\Gamma}$ is then obtained by taking an inverse of this matrix.

To compute the CRB matrix of the figures of merit, which are the noise-to-slope values, we need the Jacobian matrix of the function that computes the NSR values $\boldsymbol{\gamma} = \{\gamma_k, k = 1, \ldots, K\}$ from the parameters $\boldsymbol{\Gamma}$. Denote the Jacobian matrix as $\boldsymbol{J}$. This matrix can be obtained using the following equation:

$$
\begin{aligned}
\boldsymbol{J} &= \begin{bmatrix}
\dfrac{\partial \gamma_1}{\partial u_1} & \cdots & \dfrac{\partial \gamma_1}{\partial u_K} & \dfrac{\partial \gamma_1}{\partial v_1} & \cdots & \dfrac{\partial \gamma_1}{\partial v_K} & \dfrac{\partial \gamma_1}{\partial \hat{\sigma}_1} & \cdots & \dfrac{\partial \gamma_1}{\partial \hat{\sigma}_K} & \dfrac{\partial \gamma_1}{\partial \alpha} & \dfrac{\partial \gamma_1}{\partial \beta} \\
\vdots & \ddots & \vdots & \vdots & \ddots & \vdots & \vdots & \ddots & \vdots & \vdots & \vdots \\
\dfrac{\partial \gamma_K}{\partial u_1} & \cdots & \dfrac{\partial \gamma_K}{\partial u_K} & \dfrac{\partial \gamma_K}{\partial v_1} & \cdots & \dfrac{\partial \gamma_K}{\partial v_K} & \dfrac{\partial \gamma_K}{\partial \sigma_1} & \cdots & \dfrac{\partial \gamma_K}{\partial \sigma_K} & \dfrac{\partial \gamma_K}{\partial \alpha} & \dfrac{\partial \gamma_K}{\partial \beta}
\end{bmatrix} \\
&= \begin{bmatrix}
-\dfrac{\sigma_1}{u_1^2} & \cdots & 0 & 0 & \cdots & 0 & \dfrac{1}{u_1} & \cdots & 0 & 0 & 0 \\
\vdots & \ddots & \vdots & \vdots & \ddots & \vdots & \vdots & \ddots & \vdots & \vdots & \vdots \\
0 & \cdots & -\dfrac{\sigma_K}{u_K^2} & 0 & \cdots & 0 & 0 & \cdots & \dfrac{1}{u_K} & 0 & 0
\end{bmatrix}
\end{aligned}
\tag{24}
$$

Then, the CRB matrix of the NSR values can be computed using Eq. (8) and Eq. (24). Finally, based on the order of the true NSR values, the CRB-implied probabilities of correctly ranking the QI methods and identifying the most precise QI method can be computed using Eqs. (11) and (12), respectively.

## Appendix B. Stability of the Empirically Estimated Ranking Probabilities With Respect to the Number of Realizations

To assess the stability of the empirically estimated ranking probabilities, we repeated the numerical experiment in Sec. 3.1 using increasing numbers of realizations ranging from 50 to 5000. This analysis was performed for sample sizes of 25, 30, and 40, which represent the lower end of the investigated sample-size range.

As shown in Fig. 5, the empirically estimated probabilities became relatively stable at approximately 500 realizations for the investigated sample sizes, for both correctly ranking the QI methods and correctly identifying the most precise method. Only small fluctuations were observed as the number of realizations was further increased to 5000. Based on these results, 500 realizations were used to compute the empirical ranking probabilities.

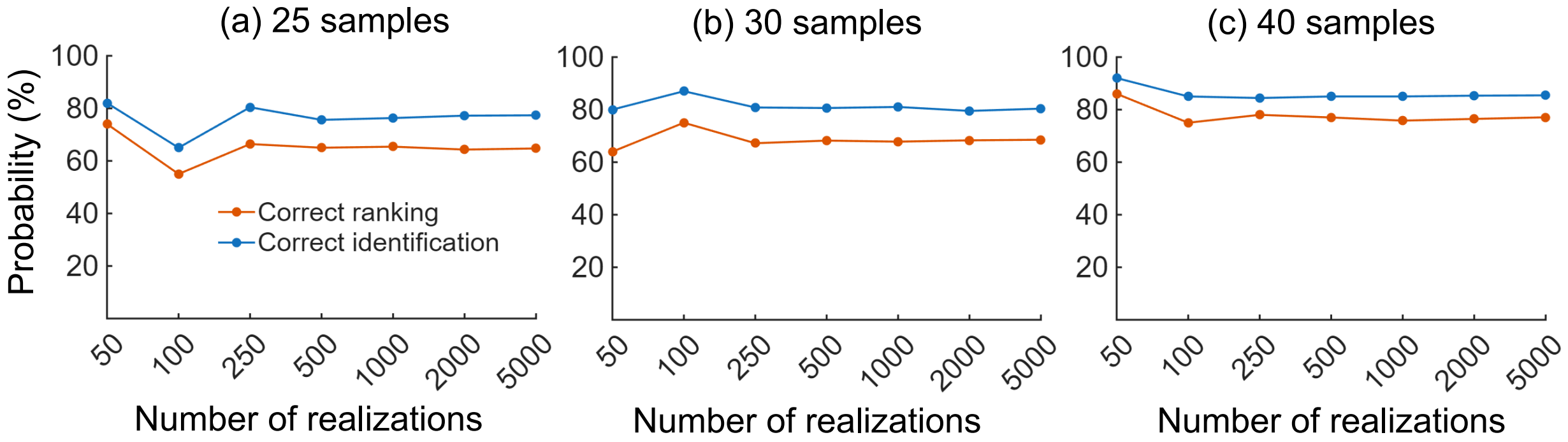

**Fig. 5.** Empirically estimated ranking probabilities as a function of the number of realizations for sample sizes of (a) 25, (b) 30, and (c) 40. Results are shown for correctly ranking all three QI methods and correctly identifying the most precise method.

## Appendix C: The CRB-implied probabilities for Different Shapes of True-Value Distribution

As described in Sec. 3.1, we additionally investigated the impact of sample size on the CRB-implied ranking probabilities for a symmetric Beta distribution with shape parameters $\{3, 3\}$ and a left-skewed Beta distribution with shape parameters $\{2, 1.5\}$. All other experimental settings were consistent with Sec. 3.1.

As shown in Figs. 6 and 7, for both additional true-value distributions, we observed that the CRB-implied probabilities fell within the corresponding 95% Wilson confidence intervals of the empirically estimated probabilities at all investigated sample sizes, again supporting compatibility between the CRB-implied and empirically estimated probabilities within simulation uncertainty. In addition, the CRB-implied probabilities increased with sample size and approached 100%. These observations were consistent with those obtained using the right-skewed Beta distribution in Sec. 4.1.

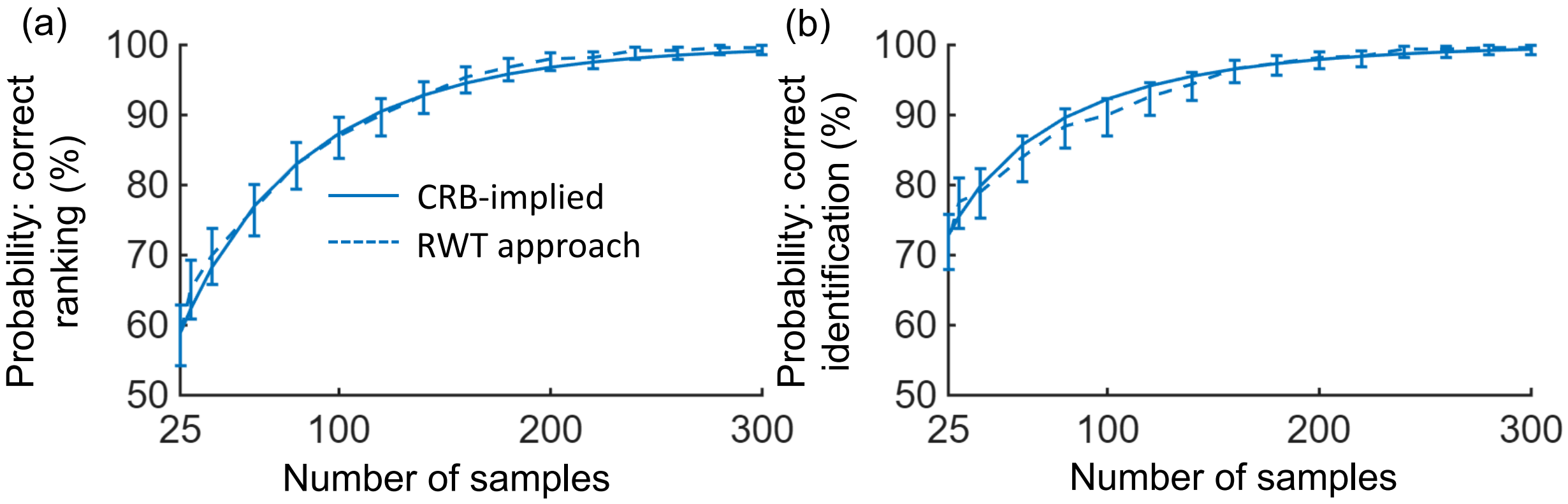

**Fig. 6** Comparison of the CRB-implied probabilities (solid lines) vs. the empirically estimated probabilities (dashed lines) for a symmetric Beta true-value distribution with shape parameters 3 and 3. Results are shown for (a) correctly ranking all three QI methods and (b) correctly identifying the most precise QI method as a function of sample size. Error bars denote the 95% Wilson confidence intervals of the empirically estimated probabilities.

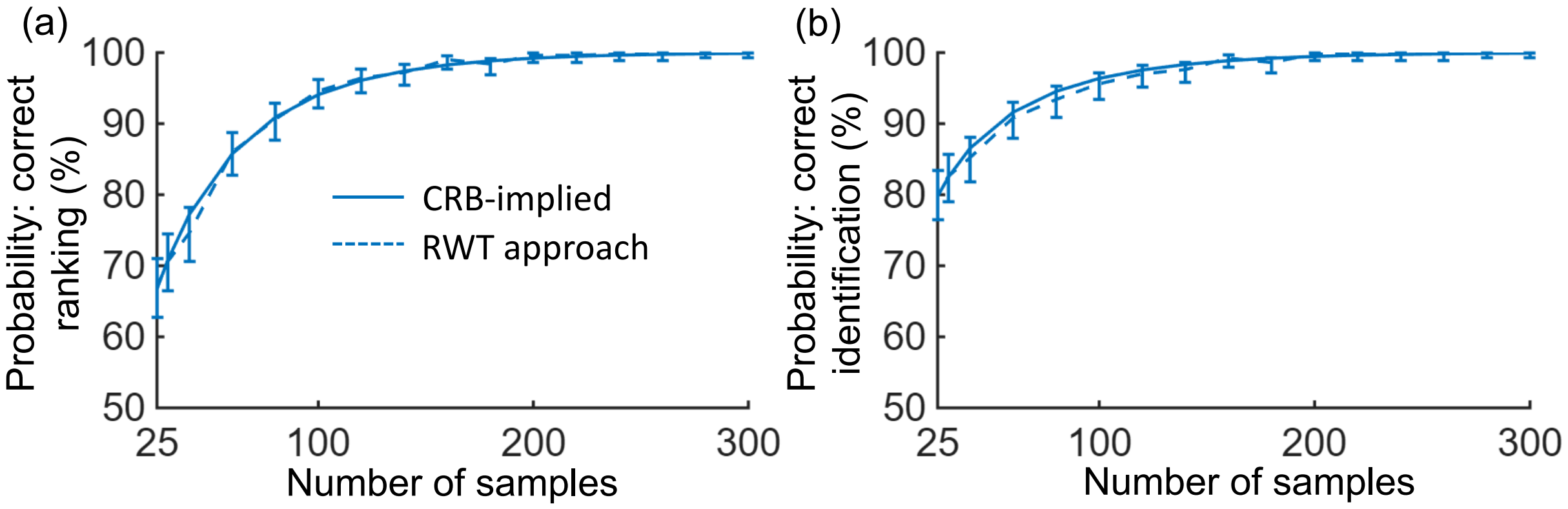

**Fig. 7** Comparison of the CRB-implied probabilities (solid lines) vs. the empirically estimated probabilities (dashed lines) for a left-skewed Beta true-value distribution with shape parameters 2 and 1.5. Results are shown for (a) correctly ranking all three QI methods and (b) correctly identifying the most precise QI method as a function of sample size. Error bars denote the 95% Wilson confidence intervals of the empirically estimated probabilities.

## Appendix D: Computation of CRB-Implied Ranking Probability When ground truth is Available

When ground truth is available, there is no need to marginalize over the true value. Under the assumption that the noise of different QI methods is uncorrelated, the linear-relationship parameters for each QI method can be estimated separately.

Let us consider estimating the linear-relationship parameters for the $k^{th}$ QI method. Denote the slope, $u_k$, the bias, $v_k$, and the noise standard deviation, $\sigma_k$, for the $k^{th}$ QI method by $\boldsymbol{\eta}_k = \{u_k, v_k, \sigma_k\}$. For the $p^{th}$ sample, the joint probability of true value $a_p$ and the measurement given by $k^{th}$ QI method $\hat{a}_{p,k}$ can be written as

$$\text{pr}\left(\hat{a}_{p,k}, a_p | \boldsymbol{\eta}_k, \boldsymbol{\Omega}\right) = \text{pr}\left(a_p | \boldsymbol{\Omega}\right) \text{pr}\left(\hat{a}_{p,k} | a_p, \boldsymbol{\eta}_k\right), \tag{25}$$

where $\boldsymbol{\Omega}$ denotes the true value distribution parameters.

Denote the measurements yielded by the $k^{th}$ QI method for $P$ samples by $\widehat{\boldsymbol{\mathcal{A}}}_k = \{\hat{a}_{p,k}, p = 1, \ldots, P\}$. By assuming the true values of $P$ samples are independent, we can write the log-likelihood function as

$$\begin{aligned} \mathcal{L}\left(\boldsymbol{\eta}_k, \boldsymbol{\Omega} | \widehat{\boldsymbol{\mathcal{A}}}_k, \{a_p\}\right) &= \sum_{p=1}^{P} \ln \text{pr}\left(\hat{a}_{p,k}, a_p | \boldsymbol{\eta}_k, \boldsymbol{\Omega}\right) \\ &= \sum_{p=1}^{P} \ln \text{pr}\left(a_p | \boldsymbol{\Omega}\right) + \ln \text{pr}\left(\hat{a}_{p,k} | a_p, \boldsymbol{\eta}_k\right). \end{aligned} \tag{26}$$

The FIM for linear-relationship parameters can be computed using the equation shown below:

$$\boldsymbol{F} = -\begin{bmatrix} \langle \dfrac{\partial^2 \mathcal{L}}{\partial u_k \partial u_k} \rangle & \langle \dfrac{\partial^2 \mathcal{L}}{\partial u_k \partial v_k} \rangle & \langle \dfrac{\partial^2 \mathcal{L}}{\partial u_k \partial \sigma_k} \rangle \\ \langle \dfrac{\partial^2 \mathcal{L}}{\partial v_k \partial u_k} \rangle & \langle \dfrac{\partial^2 \mathcal{L}}{\partial v_k \partial v_k} \rangle & \langle \dfrac{\partial^2 \mathcal{L}}{\partial v_k \partial \sigma_k} \rangle \\ \langle \dfrac{\partial^2 \mathcal{L}}{\partial u_k \partial \sigma_k} \rangle & \langle \dfrac{\partial^2 \mathcal{L}}{\partial v_k \partial \sigma_k} \rangle & \langle \dfrac{\partial^2 \mathcal{L}}{\partial \sigma_k \partial \sigma_k} \rangle \end{bmatrix}, \tag{27}$$

where the expectation $\langle \cdot \rangle$ is taken with respect to $\hat{a}_{p,k}$ and $a_p$.

Using Eqs. (25)-(27), we can write the FIM as

$$\boldsymbol{F} = \frac{P}{\sigma_k^2} \begin{bmatrix} \langle a_p^2 \rangle_{a_p} & \langle a_p \rangle_{a_p} & 0 \\ \langle a_p \rangle_{a_p} & 1 & 0 \\ 0 & 0 & 2 \end{bmatrix}. \tag{28}$$

By taking inverse of the FIM, we can obtain the CRB matrix for the linear-relationship parameters of $k^{th}$ QI method, denoted by $\text{CRB}(\boldsymbol{\eta}_k)$. To further compute the CRB of NSR for $k^{th}$ QI method, we use the Jacobian matrix of the function that computes $\gamma_k$ from $\boldsymbol{\eta}_k$. The Jacobian matrix can be given by

$$
\begin{aligned}
\boldsymbol{J} &= \begin{bmatrix} \dfrac{\partial \gamma_k}{\partial u_k} & \dfrac{\partial \gamma_k}{\partial v_k} & \dfrac{\partial \gamma_k}{\partial \sigma_k} \end{bmatrix} \\
&= \begin{bmatrix} -\dfrac{\sigma_k}{u_k^2} & 0 & \dfrac{1}{u_k} \end{bmatrix}.
\end{aligned} \tag{29}
$$

Then, the CRB of the NSR for the $k^{th}$ QI method can be computed using

$$
\text{CRB}(\gamma_k) = \boldsymbol{J}[\text{CRB}(\boldsymbol{\eta}_k)]\boldsymbol{J}^T. \tag{30}
$$

The CRB of NSR values for all the QI methods can be computed using similar steps. The CRB-implied probabilities of correctly ranking all the QI methods and identifying the most precise QI method can be further computed using Eqs. (11)-(12) based on the order of the true NSR values.

## Appendix E: Asymptotic Relative Efficiency of FoM Estimation With and Without Ground Truth

Table 1. Asymptotic relative efficiency of FoM estimation without ground truth relative to estimation with ground truth for the three QI methods sets. ARE is defined as the ratio of the CRB with ground truth to the CRB without ground truth for each FoM.

| QI methods set | FoM<br>QI method 1 | FoM<br>QI method 2 | FoM<br>QI method 3 |
| --- | --- | --- | --- |
| **True NSRs Well separated** | 0.23 | 0.05 | 0.34 |
| **True NSRs Moderately separated** | 0.19 | 0.09 | 0.24 |
| **True NSRs Slightly separated** | 0.18 | 0.11 | 0.21 |

## Disclosures

The authors have declared that no conflicts of interest exist.

## Code, Data, and Materials Availability

The code for replicating the findings described in this manuscript can be freely accessed through https://github.com/Aria-YanLiu/NGS-CRB.git

## Acknowledgments

This work was supported in part by the National Institute of Biomedical Imaging and Bioengineering of the National Institute of Health under Grants R01-EB031051, R01-EB031962 and NSF CAREER Award 2239707. We would like to also thank Barry A. Siegel, MD, for inputs related to the clinical context of this work, Ziping Liu, PhD, for helpful discussion.